\documentclass[pdflatex,sn-nature]{sn-jnl}

\usepackage{svg}
\usepackage{graphicx}%
\usepackage{multirow}%
\usepackage{amsmath,amssymb,amsfonts}%
\usepackage{amsthm}%
\usepackage{mathrsfs}%
\usepackage[title]{appendix}%
\usepackage{xcolor}%
\usepackage{textcomp}%
\usepackage{manyfoot}%
\usepackage{booktabs}%
\usepackage{algorithmicx}%
\usepackage{algpseudocode}%
\usepackage{listings}%
\usepackage{dsfont}   
\usepackage{xr}
\usepackage{tikz}
\usetikzlibrary{positioning,arrows.meta}

\theoremstyle{thmstyleone}%
\theoremstyle{thmstyletwo}%

\theoremstyle{thmstylethree}%

\begin{document}

\title{Data centres on the distribution grid underuse their connection capacity}


\author*[1]{\fnm{Chiara} \sur{Fusar Bassini}}\email{c.fusarbassini@ucl.ac.uk}


\affil[1]{\orgdiv{Energy Institute}, \orgname{University College London}, \orgaddress{\street{Central House, 14 Upper Woburn Place}, \city{London} \postcode{WC1H 0NN}\state{}, \country{United Kingdom}}}

\abstract{Data centres are a growing source of electricity demand, yet empirical evidence on their facility-level operation is scarce. Here we analyse three years (2023–25) of hourly utilisation data for 76 co-located and enterprise data centres connected to a distribution network in England. We find that connection capacity is systematically underutilised: on average, data centres peak at 41\% of their contracted capacity and use less than a quarter of it. Demand is flat, follows business hours and increases on hot days, consistent with cooling demand. It is also predictable: our proposed model, which learns site-specific vector representations, reduces next-day forecast error by 28\% relative to a persistence baseline. Demand peaks are rare (2\% of hours) and concentrated in a few sites. As more data centres queue for grid connection, planners should account for this largely unused capacity and favour non-firm connection agreements.}




\maketitle
\section{Introduction}
\textbf{Data centre pipeline.} Data centres are the physical backbone of the digital economy, and the growing adoption of AI is set to increase their electricity demand at a galloping pace. The International Energy Agency expects global power consumption from data centres to roughly double by 2030, reaching about 945~TWh, or just under 3\% of global electricity demand~\cite{iea2025energyai}. Great Britain faces one of the largest project
pipeline in Europe: in June 2025, the nationwide connection queue stood at 73 GW – peak demand that year was 45 GW~\cite{ofgem2026curate}. Most of this capacity stems from hyperscale
projects connecting at the transmission level, but distribution system operators are
also confronted with a large pipeline. In the London, East and South East England
area, operated by UK Power Networks (UKPN), there are currently 7.3 GW of data
centre capacity queuing for grid connection – more than six times what is currently
connected~\cite{ukpn2026dclocalauthority}.
\newline \newline
\textbf{Data centres and the grid.} A key question is how to integrate the additional load from data centres without undermining grid reliability, security and sustainability.  Three factors will be pivotal to successful integration. The first one is capacity utilisation: planning often assumes that new facilities draw power close to their connection capacity, but recent evidence suggests actual usage is considerably lower~\cite{norris2025puzzle}. Since the costs of grid expansion are often passed on to all consumers~\cite{feng2026datacentres}, costly oversizing should be avoided. The second factor is weather. Data centres require operating temperatures below 27 \textdegree C~\cite{capozzoli2015cooling}, and additional cooling demand on hot days should be quantified, as it can coincide with periods when the grid is already stressed~\cite{alexander2026heatwaves}. The last factor is operational behaviour. Ideally, new demand should be both flexible and predictable. Flexible data centre load could help balance variable renewable generation and allow more demand to be connected~\cite{norris2025rethinking}. Predictability is crucial for grid stability, because sudden spikes in demand (e.g. due to AI training~\cite{bashir2026barrier}) or abrupt drops can trigger critical grid conditions, such as in Virginia~\cite{nerc2025incident}. To assess each one of these factors we require empirical evidence on data centre operation, which this study provides.
\newline \newline
\textbf{Contributions.} We analyse the power usage of 76 co-located and enterprise data centres connected at a distribution level, using three years (2023–25) of hourly data from distribution system operator UKPN. Our study makes three contributions. First, we quantify the extent of connection redundancy, showing that more than half the contracted connection capacity is often not used. Second, we provide empirical evidence on whole-facility consumption on hot days, revealing a significant increase that is consistent with cooling demand. Third, we show that data centre power consumption is predictable. Our proposed model, Encdec-DC, forecasts next-day utilisation with a 28\% lower test error than the baseline. Peaks in utilisation are rare (around 2\%) and concentrated among few units. Together, our findings directly inform grid planning at a distribution level: they suggest that co-located and enterprise data centres in England hold redundant connection agreements and have predictable loads, strengthening the case for non-firm connection agreements and market-based flexibility incentives.

\section{Connection capacity is largely unused}\label{sec:oversize}
\begin{figure}[htbp]
    \centering
    \includegraphics[width=\linewidth]{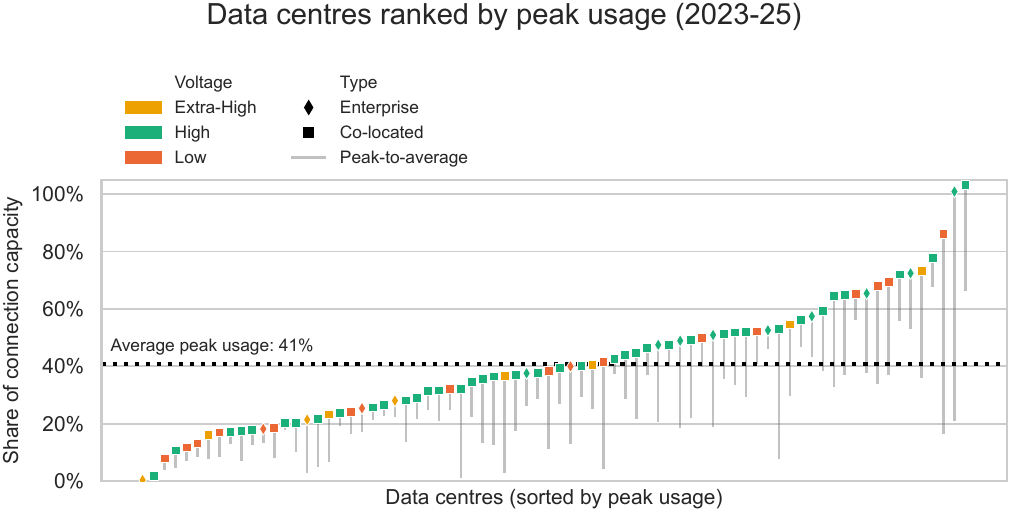}
    \caption{Data centres ranked by peak hourly utilisation (2023–25). Markers show the maximum value (colour: voltage level; shape: type); the grey line shows the peak-to-average ratio.}
    \label{fig:distribution}
\end{figure}

\begin{figure}
    \centering
    \includegraphics[width=\linewidth]{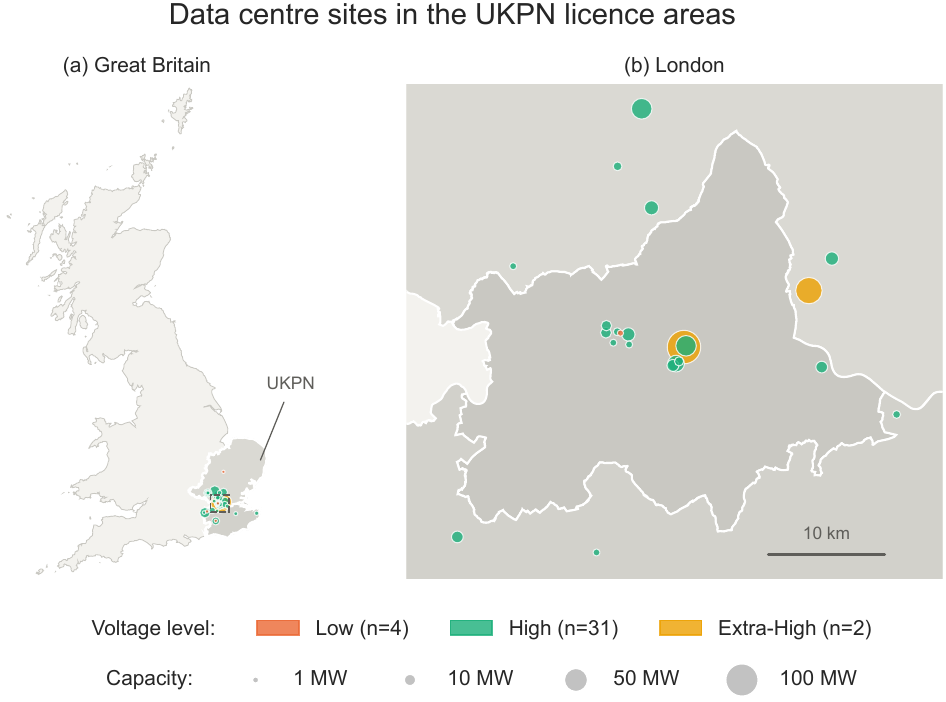}
\caption{Location of the 37 identified data centres (a) within all UKPN licence areas (b) in its London licence area, where most sites are located. Dots are coloured by voltage level and proportional to site capacity. Sites are identified from Ornaq~\cite{ornaq} and may not accurately represent UKPN sample.} 

    \label{fig:map}
\end{figure}

\textbf{Usage statistics.} We select a sample of 76 data centres located within UKPN licence areas (see Section~\ref{sec:methods}). Overall, the sample is underusing its connection capacity. Figure~\ref{fig:distribution} displays peak power usage in 2023–25 as a share of connection capacity. The peak consumption of data centres is often much lower than their allocated connection capacity and lies on average at around 41\%. However, for most facilities, average consumption is significantly lower than that. Only 5 data centres use on average more than half of their connection capacity and sample-level average utilisation lies at 23\%, meaning that, on average, facilities consume less than a quarter of their connection capacity. 
Higher voltage levels appear more strongly underutilised, with a 1.7 times higher mean utilisation at high voltage than at extra-high voltage (15\%). 
Connection usage also did not rise uniformly over time; on the contrary, for 65\% of sample facilities, average utilisation was higher in 2023 than in 2025. These low utilisation rates are contrary to common belief, but they align with previous findings for co-located and enterprise data centres~\cite{norris2025puzzle,shehabi2024datacenter}.
\newline \newline
\textbf{Absolute load and headroom.} 
Our analysis highlights a systematic redundancy in the connection capacity of data centres in the sample, but it offers limited insight into its magnitude. To obtain plausible absolute values, we identify 37 data centres (Figure~\ref{fig:map}) from a public dataset~\cite{ornaq}  and estimate the average capacity at different voltage levels. Figure~\ref{fig:headroom} in the appendix plots estimated maximum demand by facility (in MW) against its average headroom, i.e.~unused connection capacity; the dot size represents the peak-to-average ratio of the facility. 
The average unused capacity tends to be considerably larger than peak consumption. On average, maximum load lies at respectively 0.2 MW (low voltage), 5.0 MW (high) and 27.6 MW (extra-high), against a corresponding mean headroom of 0.4 MW, 8.6 MW and 72.0 MW. Across all units, headroom grows less than proportionally to peak load: a tenfold increase in maximum load corresponds to a sixfold increase in headroom (linear fit on logarithmically scaled values, $R^2 = 0.71$). 
\section{Demand follows business hours and increases with temperature} \label{sec:hot}
\begin{figure}[htbp]
    \centering
\includegraphics[width=\linewidth]{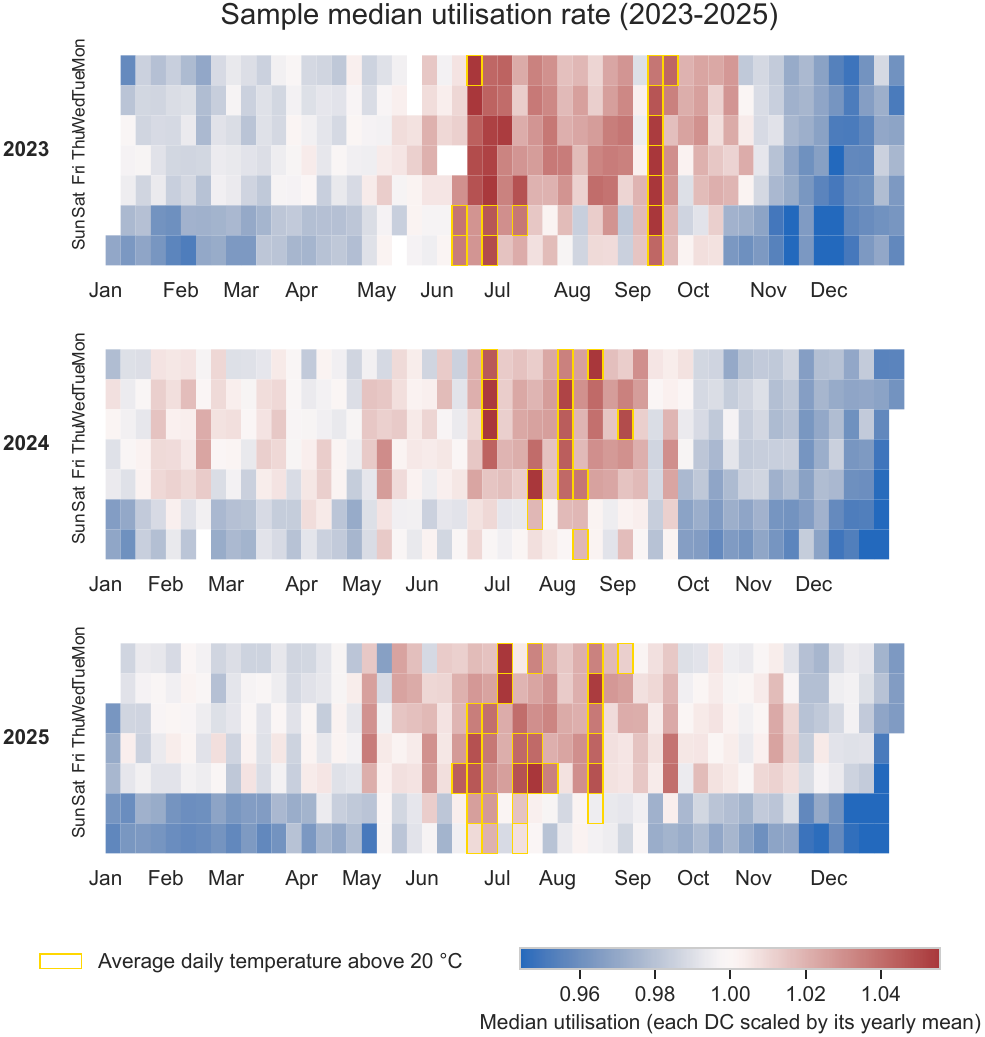}
    \caption{Median relative utilisation of sample facilities. The utilisation of each data centre is scaled by its own yearly mean (red: above average; blue: below). Days with an average temperature above 20 \textdegree C are framed in gold.}
    \label{fig:calendar}
\end{figure}

\textbf{Load profiles.} 
Table~\ref{tab:daily} in the appendix summarises daily and weekly patterns in consumption, grouped by voltage level. To describe the daily cycle, we compute each facility's daily profile, i.e. its average utilisation for each hour of the day; the daily swing is the difference between the highest and the lowest value of this profile (Equation~\ref{eq:day}). To measure weekend effects, we compare the average daily utilisation during the week against the weekends (Equation~\ref{eq:wkd}). 
On average, facilities show a daily swing of 2\% of connection capacity, or 9\% of their mean utilisation level. Its timing is consistent across the sample: for over 80\% of the units, utilisation reaches its minimum in the early morning (03:00 to 07:00) and its peak during the day (12:00 to 16:00). Moreover, most facilities (96\%) consume less at weekends, on average by a difference of 0.7\% of connection capacity, or 4\% of their mean utilisation level. The timing of the weekend and daily effects points to a workload-driven component of demand linked to business activity, with the daily cycle likely compounded by cooling demand. 
\newline \newline 
\textbf{Impact of cooling.} Cooling demand, which accounts for up to 30\% of data centre consumption~\cite{iea2025energyai}, increases as outdoor temperatures approach the 27 \textdegree C maximum recommended inlet temperature for servers~\cite{capozzoli2015cooling}. This pattern is clearly visible in our sample. Figure~\ref{fig:calendar} shows the daily median power usage of sample units, each normalised by its annual mean to remove differences in scale between facilities: days with an average temperature above 20 \textdegree C closely match days of highest median usage. To separate temperature effects from seasonality, we regress average daily power usage on month, weekend and unit dummies and on the number of degrees by which the daily mean temperature exceeds 20 \textdegree C (Equation~\ref{eq:hot}). The panel regression achieves an $R^2$ above 0.9; temperature effects are strongly significant ($p <0.01$). Each additional degree is associated with a sample-level increase in daily utilisation of 0.3\% of contracted capacity: weighted by average capacity per voltage level, this amounts to approximately 85.5 MWh of additional daily demand per degree. Estimated separately for each facility, the temperature effect is heterogeneous and strongest for six high voltage data centres, whose power usage increases by around 1\% of their connection capacity (up to 15\% of average utilisation) for each degree above 20 \textdegree C.

\section{Our model improves next-day utilisation forecasts by 28\%}\label{sec:forecasts}
\begin{figure}[htbp]
    \centering
    \includegraphics[width=\linewidth]{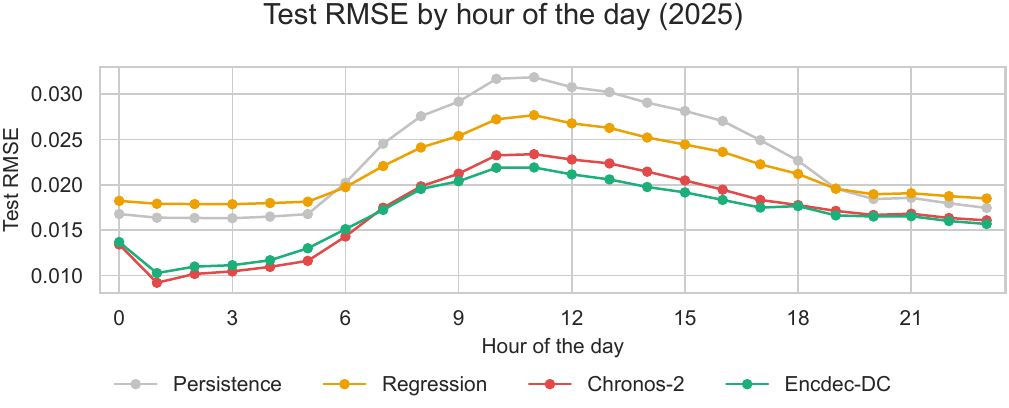}
    \caption{Average test root mean squared error (RMSE) by hour of the day for each model.}
    \label{fig:errors_by_hour}
\end{figure}

\textbf{Relative forecasts.} Predicting next-day power usage of data centres can support system operators to accurately schedule generation and procure reserves accordingly. We compare next-day forecasts for Encdec-DC, our model of choice, against three benchmarks: day-before persistence, regression and Chronos-2~\cite{chronos}. Encdec-DC is a global model, but includes site-specific vector representations that learn the differences in usage between facilities. We refer to Table~\ref{tab:model_comparison} for an overview of the models and Table~\ref{tab:forecasts} for key results. Encdec-DC is the most accurate model on the test year (2025), closely followed by Chronos-2. Its test root mean squared error (RMSE) improves on persistence by 28\%, achieving an error below 0.02, or 1.7\% of contracted capacity. Errors follow a common daily pattern, displayed in Figure~\ref{fig:errors_by_hour}: RMSE grows with relative power usage during the day, peaking between 10:00 and 11:00. Chronos-2 is the most accurate model in the early morning, but its performance worsens relative to Encdec-DC during peak hours.  
\newline \newline
\textbf{Capacity-weighted errors.} A limitation of pooled sample metrics is that they implicitly treat all data centres as equally important. From the perspective of a grid operator, this assumption is unrealistic, because an accurate forecast for a facility with over 100 MW of connected capacity is considerably more valuable than one for a site whose consumption rarely exceeds a few kilowatts. We use the average capacity of 37 identified data centres (Figure~\ref{fig:map}, Section~\ref{subsec:data} for the methodology) to weight units differently across voltage levels. Table~\ref{tab:errors_by_level} reports the resulting test errors. Weighting errors does not alter the model ranking, and Encdec-DC is still the best model in terms of test RMSE. However, errors now have a clearer physical meaning. Extra-high voltage data centres, which have a mean capacity of nearly 85 MW, display an average test RMSE of 1.53 MWh: for low voltage data centres, which have an average site capacity of less than 500 kW, the average test RMSE lies below 0.01 MWh. 
\newline \newline 
\textbf{Facility-level error.} The improvements offered by our proposed model are most evident at the level of individual data centres. Since RMSE is measured relative to connection capacity, and facilities typically use only about 23\% of it (see Section~\ref{sec:oversize}), we evaluate facility-level performance in terms of weighted absolute percentage error (WAPE). This metric scales the error by the total absolute utilisation of the facility; for numerical stability, the scaling factor is bounded below by 1. For 51 out of 76 data centres, Encdec-DC achieves a lower test WAPE than Chronos-2. WAPE remains below 10\% for all but six units; at a median, it lies at around 2\% of total absolute utilisation. We attribute Encdec-DC's advantage to the learned site representations, which capture interpretable heterogeneity across facilities. Their two principal components, which jointly explain over 90\% of the variance, both correlate positively with mean utilisation and load factors (between 0.2 and 0.6), negatively with coefficient of variation and share of zero observations (between -0.5 and -0.1). An ablation study confirms the importance of site-specific vectors: without them, Encdec-DC test WAPE increases by 58\%, falling behind the persistence baseline. 

\begin{table}[htbp]
  \centering

  \begin{tabular}{l cc cc}
    \toprule
    & \multicolumn{2}{c}{RMSE $\downarrow$} & \multicolumn{2}{c}{WAPE $\downarrow$} \\ 
    \cmidrule(lr){2-3} \cmidrule(lr){4-5}
    Model & Train & Test & Train & Test \\
    \midrule
    Persistence & 0.0246          & 0.0236          & 0.0332          & 0.0345          \\ 
    Regression  & 0.0212          & 0.0219          & 0.0337          & 0.0394          \\ 
    Chronos-2   & 0.0179          & 0.0177          & 0.0243          & 0.0250          \\ 
    Encdec-DC   & \textbf{0.0154} & \textbf{0.0171} & \textbf{0.0216} & \textbf{0.0249} \\ 
    \bottomrule
  \end{tabular}
    \caption{Load forecast errors pooled over units (train: 2023–24, test: 2025). Best value per column in bold.}
    \label{tab:forecasts}
\end{table}


\section{Peaks occur in 2\% of hours and are concentrated in few data centres}
\label{sec:peak-results}
\textbf{Rare peaks.} Unexpected peaks in consumption are particularly costly because system operators must cover them with expensive short-term reserves. We therefore include a dedicated analysis of peaks in the power usage of data centres in the sample. We define an hour as a peak hour when the utilisation rate of a data centre is more than 1.5 times its rolling monthly average, which lies at the lower end of peak-to-average ratios reported for conventional data centres~\cite{li2024unseen}. 
Peak hours account for 1.6\% of all hours in the training years (2023–24) and 2.1\% in the test year (2025), although significant heterogeneity exists across units. Only 44 of the 76 units have at least one peak hour in the three-year period, and 15 units account for 90\% of all peak hours. Enterprise and low-voltage facilities peak more often (respectively 2.7\% and 3.7\% of their utilisation hours) than co-located and higher-voltage ones. Peaks are twice as frequent during working hours (08:00–17:00 local time) as outside them and about 2.4 times as frequent on weekdays as at weekends. Peak frequency shows no consistent relationship with outdoor temperature, although peaks are more frequent on a few colder days, where average temperature lie below 1 \textdegree C and average peak share at 3.1\%.
\newline\newline  
\textbf{Site-specific frequency.} To predict peak occurrence, we compare the four models introduced in Section~\ref{sec:forecasts}, modified to predict a binary variable (peak/no peak) as described in Section~\ref{subsec:models}. 
Table~\ref{tab:peak-results} reports Brier score (MSE of predicted probabilities), precision, recall, and $F_1$ score. Encdec-DC and Chronos-2 achieve the best Brier and $F_1$ scores. However, no model can accurately predict units with occasional peaks ($<1\%$ of their test hours). Their $F_1$ scores remain below 0.2, and their peaks appear to be isolated events that cannot be anticipated from historical values. For facility with moderate peak share between 1 and 5\%, Encdec-DC shows a precision of over 90\%, but its recall drops to 30\%, making Chronos-2 a more balanced model. The two models perform similarly for frequently peaking units (at least 5\% of the time), with precision of up to 84\% and recall of up to 72\%. Pooled over all units, persistence shows the best recall, indicating that peaks are often persistent and tend to recur on consecutive days rather than in isolation (see Figure~\ref{fig:peak_forecast} in the appendix).
\begin{table}[htbp]
  \centering
  \begin{tabular}{l cc cc cc cc}
    \toprule
    & \multicolumn{2}{c}{Brier score $\downarrow$} & \multicolumn{2}{c}{Precision $\uparrow$} & \multicolumn{2}{c}{Recall $\uparrow$} & \multicolumn{2}{c}{$F_1$ $\uparrow$} \\
    \cmidrule(lr){2-3} \cmidrule(lr){4-5} \cmidrule(lr){6-7} \cmidrule(lr){8-9}
    Model & Train & Test & Train & Test & Train & Test & Train & Test \\
    \midrule
    Persistence    & 0.011         & 0.012             & 0.638         & 0.709         & \textbf{0.635} & \textbf{0.714} & 0.637 & 0.712 \\
    Regression  & 0.008         & 0.011             & 0.717         & 0.770         & 0.482          & 0.457          & 0.576 & 0.573 \\
    Chronos-2   & 0.008         & \textbf{0.008}    & \textbf{0.767}& \textbf{0.810}& 0.595          & 0.704          & 0.670 & \textbf{0.753} \\
    Encdec-DC   & \textbf{0.007}& \textbf{0.008}    & 0.765         & 0.799         & 0.633          & 0.677          & \textbf{0.692} & 0.733 \\
    \bottomrule
  \end{tabular}

    \caption{Peak forecast performance pooled over units (train: 2023–24, test: 2025). Best value per column in bold.}
      \label{tab:peak-results}
\end{table}

\section{Discussion}\label{conc}
\textbf{Key takeaways.} Our results challenge the assumption that data centres fully use the capacity they request. The analysed sample, which includes enterprise and co-located data centres on the UKPN distribution grid, show systematic redundancy in the allocated capacity. Across 76 sites, peak consumption lies on average at 41\% of the contracted connection capacity, and facilities use on average less then a quarter than that, with no sample-wide evidence of an increase in utilisation over time. The daily and weekly profiles show higher utilisation during business hours and on weekdays. Consistent with cooling demand, utilisation rises with outdoor temperature, on average by 0.3\% per additional degree above 20 \textdegree C average daily temperature. Next-day power utilisation is well predictable: our proposed model, Encdec-DC, improves test RMSE on the persistence baseline by 28\% and can identify peak hours with a 80\% precision. Together, these results suggest that the gap between contracted and used capacity is stable and predictable. This points to a structural oversizing of connection capacity, much of which remains unused even during demand peaks.
\newline \newline
\textbf{For policymakers.} The mismatch between contracted and used connection capacity has important policy implications. At a distribution level, low connection utilisation appears to be a structural feature of data centre planning and operation. The persistent gap suggests redundancy built into connection requests, reflecting either required safety margins or capacity reserved for growth. Although our data cannot separate the two, we find no evidence of growth in utilisation over 2023–25. If network planning is based on contracted rather than observed demand, the current project pipeline risks overbuilding, potentially at the costs of all network users~\cite{feng2026datacentres}. Better transparency, through reporting schemes or utilisation targets, would allow planners to base these decisions on evidence rather than assumptions~\cite{norris2025puzzle}. Moreover, since redundant connection capacity is needed only in rare failure events, it does not need to be firm. Our results therefore support connection arrangements based on measured rather than requested capacity, such as flexible connection agreements, which are currently being discussed by regulators~\cite{ofgem2026connect}. Given the observed weather sensitivity, such agreements should account for summer peaks, particularly under a warming climate. 
\newline \newline
\textbf{Limitations and outlook.} This study offers the first empirical analysis of data centre operation at a distribution level in England, based on three years of data (2023–25) from a network operator. Hyperscale and other extra-large facilities, which typically connect at the transmission level, therefore fall outside its scope. Data anonymisation also prevents us from investigating heterogeneity in site characteristics across the facilities in our sample. In particular, local weather conditions (e.g.~regional droughts), size and age could affect operational performance, while ownership has been shown to influence the quality of data reporting~\cite{schulze2025transparency}. Similarly, we cannot observe whether connection capacities changed over the study period, for instance through capacity upgrades or reductions, which could affect metrics expressed relative to connection capacity. Overall, our results provide a first empirical basis for characterising the power usage of co-located and enterprise data centres. As increasingly large facilities connect to the transmission grid~\cite{ofgem2026curate}, this analysis could be extended to reveal whether their operation follows similar patterns, provided that comparable data are made available.
\section{Methods}\label{sec:methods} 
\subsection{Data} \label{subsec:data} 
\textbf{Main dataset.} Our main data source is the Data Centre Demand Profiles dataset published by UK Power Networks (UKPN), the electricity distribution network operator for London and the South East and East of England~\cite{ukpn_datacentre_profiles}. The dataset contains half-hourly electricity demand profiles for 96 anonymised data centres between January 2023 and September 2026. For anonymisation purposes, values are reported as utilisation rates, defined as current electricity import at the site relative to its connection capacity. Each facility is classified by type, as co-located or enterprise, and by the voltage level of its connection, i.e.~low, high or extra-high voltage. Co-located data centres lease computing racks to multiple tenants, whereas enterprise data centres are operated by a single organisation for its own use. Voltage levels in UK Power Networks are below 1 kV (low), 2 to 22 kV (high) and above 22 kV (extra-high)~\cite{ukpn_glossary}.
\newline \newline 
\textbf{Preprocessing.} We retain 76 of the original 96 data centres, observed over a three-year study period (2023–25). Units are excluded if they report less than 365 days of activity, show no consumption for more than 30\% of the time, exceed a 100\% utilisation rate for more than one day of observations, or take fewer than 2 distinct values. This ensures that we only include data centres with a sufficiently long history and enough variation for model training, while discarding those that are mostly idle or report implausible values. We aggregate the half-hourly values to hourly utilisation rates to match the resolution of the most liquid day-ahead market in Great Britain. 
We use a single weather station in central London for temperature data, as site locations are anonymised. The descriptive analysis uses observed temperatures from Meteostat~\cite{meteostat}, with hot days being those with a daily average above 20 \textdegree C. The predictive models use historical forecasts from Open-Meteo~\cite{openmeteo}, with hot days being those with a daily maximum above 20 \textdegree C. In addition, we flag peak hours, i.e.~hours $t$ where the power utilisation of facility $i$ exceeds 1.5 times its average for the preceding 30 days (720 hours):
\begin{equation}
  P_{i,t} =
  \begin{cases}
    1 & \text{if } u'_{i,t} > \dfrac{1.5}{720} \displaystyle\sum_{k=1}^{720} u'_{i,t-k}, \\[1ex]
    0 & \text{otherwise},
  \end{cases} \label{eq:peak}
\end{equation}
whereby $u'_{i,t} := u_{i,t} + \varepsilon$, and $\varepsilon := 10^{-3}$ is added to stabilise the calculation during long periods where utilisation is close to zero.
\newline \newline
\textbf{Geolocating sites.} As previously mentioned, data centres are anonymised, and their demand is scaled by their connection capacity. To estimate a plausible range for the aggregated demand of the sample, we select sites that are located within UKPN licence areas~\cite{neso2024dno} from a public database which tracks existing data centres~\cite{ornaq}. For some sites, missing information is completed through additional manual research, giving us 37 identified facilities. Each facility is then mapped to a voltage level based on its stated capacity in MW: low $[0.1, 1)$, high $[1, 50)$ or extra-high $[50, 150)$. Note that capacities are approximate for three reasons. First, the selected sites and the chosen voltage ranges may not accurately reflect UKPN sample. Second, publicly stated capacities usually refer to IT load and, depending on the source, may or may not include cooling and other facility overheads. Finally, connection capacities are expressed in MVA, while capacities are stated in MW: therefore, we implicitly assume a power factor of 1, as modern data centre equipment typically operates close to unity.

\subsection{Models} \label{subsec:models}
\textbf{Forecasting setup.} To forecast the next-day utilisation of data centres in the sample, we compare Encdec-DC, an encoder–decoder model adapted to this predictive task, against three alternative approaches: day-before persistence, panel regression and Chronos-2~\cite{chronos}, a state-of-the-art zero-shot model. Table~\ref{tab:model_comparison} summarises their main characteristics, while Section~\ref{subsec:encdec} depicts Encdec-DC architecture. All models forecast the same 24-hour horizon, and are evaluated on 2025, while 2023–24 serve as the training period for the models which require fitting or training (respectively, panel regression and Encdec-DC). The baseline is day-before persistence, which repeats the utilisation rate of each data centre from the same hour of the previous day. 
\newline\newline 
\textbf{Other models.} The panel regression uses unit fixed effects and is estimated by ordinary least squares on the training period. It includes utilisation rate with 24 and 168 hour lags as regressors, as well as temporal covariates (cyclical encodings of the hour of day and the quarter of the year, dummy indicators for weekdays and public holidays) and weather covariates (daily average temperature and a dummy for daily maximum temperature above 20 \textdegree C). Chronos-2 and Encdec-DC receive the same temporal and weather features, but use all the preceding 168 hours of operation as a context window for the model. Chronos-2 is a pre-trained time series foundation model which produces the next-day forecasts directly rather than recursively. Instead, Encdec-DC is a recurrent encoder-decoder adapted from our previous work~\cite{fusar2025revealing}, which means it generates the forecast recursively, hour by hour. It also learns an embedding for each data centre during training, which it uses to distinguish them in its predictions. 
\newline \newline
\textbf{Peak forecasting.} For peak forecasting, each model predicts whether an hour is a peak. Peaks, computed according to Equation~\ref{eq:peak}, are hours where the power usage of a facility exceeds 1.5 times its rolling monthly average. Persistence repeats day-before patterns, which means that an hour is a peak if the same hour on the previous day was also a peak. The other models return the probability of a peak. Past utilisation and past peaks are now both included as past covariates; calendar and temperature covariates are left unchanged. The regression is transformed into a logistic regression, which directly yields probabilities. Chronos-2 is applied to the series of past peaks, and its forecast, bound between 0 and 1, is interpreted as a probability. Encdec-DC is retrained to predict probabilities, whereby window scaling is omitted and the loss function is a probabilistic function which accounts for class imbalance (peaks are less than 2\% of the dataset).
\begin{table}[htbp]
    \centering
    \begin{tabular}{llllll}
\toprule
Model & Training & Scope & Site encoding & Multi-step  & Peak forecast \\
\midrule
Persistence         & No                     & Local  & No            & No & Day-before label\\
Regression          & Fitted (2023–24)       & Global & Dummy & No & Logistic regression\\
Chronos-2            & Pretrained             & Local      & No            & Direct & Clipped median \\
Encdec-DC           & Trained (2023–24)   & Global & Embedding     & Recursive & Cross-entropy loss \\
\bottomrule
    \end{tabular}
    \caption{Model overview.}
    \label{tab:model_comparison}
\end{table}
\subsection{Encdec-DC}\label{subsec:encdec}
\textbf{Model architecture.} Encdec-DC is an encoder–decoder model that predicts the next-day hourly utilisation rate of each data centre (24 hourly values) from the preceding week of observations (168 hourly values). It adapts previous model versions, used to predict concentrations of pollutants~\cite{mirzavand2023explainable} and generation of gas-fired plants~\cite{fusar2025revealing}. Both the encoder and the decoder consist of 2 stacked gated recurrent unit (GRU) layers with 1024 hidden units. The encoder processes the context window, which contains past utilisation, calendar features and weather regressors; the decoder generates the forecast autoregressively, each step based on its own previous prediction, calendar features and weather covariates for that hour.
\newline \newline 
\textbf{Main modifications.} Fig.~\ref{fig:encdec} in the appendix summarises the model architecture. We introduce two modifications to the original model. First, we add site-specific embeddings, i.e.~$d$-dimensional vector representations that are initialised at zero and learned during training. A linear layer maps each data centre to its embedding; unlike our previous architecture~\cite{fusar2025revealing}, this embedding is concatenated to the final hidden state of the encoder and used to initialise the decoder. This allows the model to learn site-specific representations while sharing all recurrent weights across sites. Second, following previous literature, we apply window scaling~\cite{kim2022reversible}, i.e.~we standardise each context window by its own mean and standard deviation. Window scaling maps inputs on a common scale, so that the model can learn differences in utilisation profiles. To avoid inflating flat context windows, the standard deviation is bounded below by 0.01.
\newline \newline 
\textbf{Model training.} The main model is trained with a mean absolute error loss. For peak prediction, we train the same architecture, without window scaling, as a binary classifier using cross-entropy loss, whereby weighting is applied to compensate for class imbalance. The procedure for optimal model selection is described in Section~\ref{sec:optuna}, and training hyperparameters are listed in Table~\ref{tab:training}.

\bmhead{Supplementary information} Supplementary Notes~\ref{sec:daily} and ~\ref{sec:optuna}, Figures~\ref{fig:headroom},~\ref{fig:peak_forecast} and~\ref{fig:encdec}, Tables~\ref{tab:daily},~\ref{tab:errors_by_level} and~\ref{tab:training}.
\bmhead{Acknowledgments}
The author is grateful for the feedback from Aidan O'Sullivan and Lynn H. Kaack.
\section*{Declarations}

\subsection*{Funding} 
This research did not receive any specific grant from funding agencies in the public, commercial, or not-for-profit sectors.
\subsection*{Competing interests} 
The author declares no competing interests.
\subsection*{Ethics approval and consent to participate} 
Not applicable.
\subsection*{Consent for publication} 
The article can be shared for non-commercial purposes as long as the authors are credited. Permission is needed for commercial re-use or sharing adapted and derivative versions.
\subsection*{Data availability} 
All original data sources are publicly available. 
\subsection*{Materials availability} 
Not applicable.
\subsection*{Code availability} 
The code is available on GitHub at \hyperlink{https://github.com/chiara-fb/dc-load-predict}{https://github.com/chiara-fb/dc-load-predict} and is archived on Zenodo at \hyperlink{https://doi.org/10.5281/zenodo.25245777}{https://doi.org/10.5281/zenodo.25245777}. It is released under the MIT licence.
\subsection*{Author contribution}
C.F.B. is the sole author and carried out all aspects of this work. 
\subsection*{Use of generative AI}
Claude (Anthropic) was used to assist with software development, visualisation and writing -- review \& editing. All AI-assisted outputs were reviewed, tested and validated by the author. 

\newpage 
\bibliography{sample}

@article{alexander2026heatwaves,
  author       = {Alexander, Anne},
  title        = {Heatwaves intensify data centre crisis},
  journaltitle = {The Ecologist},
  date         = {2026-08-25},
  year         =    {2026},
  url          = {https://theecologist.org/2026/aug/25/heatwaves-intensify-data-centre-crisis},
  note      = {Accessed: 2026-12-05}
}

@article{akiba2019optuna,
  title     = {Optuna: A Next-generation Hyperparameter Optimization Framework},
  author    = {Akiba, Takuya and Sano, Shotaro and Yanase, Toshihiko and Ohta, Takeru and Koyama, Masanori},
  booktitle = {Proceedings of the 25th ACM SIGKDD International Conference on Knowledge Discovery \& Data Mining},
  pages     = {2623--2631},
  year      = {2019},
  publisher = {ACM},
  doi       = {10.1145/3292500.3330701}
}

@misc{bashir2026barrier,
  title         = {From Barrier to Bridge: The Case for {AI} Data Center/Power Grid Co-Design},
  author        = {Bashir, Noman and Sherwood, Rob and Xie, Le and Yu, Minlan},
  year          = {2026},
  url           = {https://arxiv.org/abs/2605.03090}
}

@article{capozzoli2015cooling,
  title     = {Cooling Systems in Data Centers: State of Art and Emerging Technologies},
  author    = {Capozzoli, Alfonso and Primiceri, Giulio},
  journal   = {Energy Procedia},
  volume    = {83},
  pages     = {484--493},
  year      = {2015},
  note      = {7th International Conference on Sustainability in Energy and Buildings},
  publisher = {Elsevier},
  issn      = {1876-6102},
  doi       = {10.1016/j.egypro.2015.12.168},
  url       = {https://www.sciencedirect.com/science/article/pii/S1876610215028337}
}

@article{chronos,
  title   = {Chronos-2: From Univariate to Universal Forecasting},
  author  = {Ansari, Abdul Fatir and Shchur, Oleksandr and K{\"u}ken, Jaris and Auer, Andreas and Han, Boran and Mercado, Pedro and Rangapuram, Syama Sundar and Shen, Huibin and Stella, Lorenzo and Zhang, Xiyuan and Goswami, Mononito and Kapoor, Shubham and Maddix, Danielle C. and Guerron, Pablo and Hu, Tony and Yin, Junming and Erickson, Nick and Desai, Prateek Mutalik and Wang, Hao and Rangwala, Huzefa and Karypis, George and Wang, Yuyang and Bohlke-Schneider, Michael},
  year    = {2025},
  url     = {https://arxiv.org/abs/2510.15821}
}

@article{feng2026datacentres,
  author  = {Feng, Cheng and You, Fengqi},
  title   = {Data centres asymmetrically exacerbate energy burdens through wholesale price increases and regressive grid cost shifting},
  journal = {Nature Energy},
  year    = {2026},
  month   = nov,
  doi     = {10.1038/s41560-026-02163-x},
  url     = {https://www.nature.com/articles/s41560-026-02163-x}
}

@article{fusar2025revealing,
  title={Revealing the empirical flexibility of gas units through deep clustering},
  author={Fusar Bassini, Chiara and Xu, Alice Lixuan and S{\'a}nchez Canales, Jorge and Hirth, Lion and Kaack, Lynn H},
  booktitle={Joint European Conference on Machine Learning and Knowledge Discovery in Databases},
  pages={26--41},
  year={2025},
  publisher={Springer}
}

@techreport{iea2025energyai,
  author      = {{International Energy Agency}},
  title       = {Energy and {AI}},
  institution = {IEA},
  address     = {Paris},
  year        = {2025},
  month       = apr,
  note        = {Licence: CC BY 4.0. Accessed: 2026-11-05},
  url         = {https://www.iea.org/reports/energy-and-ai}
}

@article{kim2022reversible,
  title     = {Reversible Instance Normalization for Accurate Time-Series Forecasting against Distribution Shift},
  author    = {Kim, Taesung and Kim, Jinhee and Tae, Yunwon and Park, Cheonbok and Choi, Jang-Ho and Choo, Jaegul},
  booktitle = {International Conference on Learning Representations (ICLR)},
  year      = {2022},
  url       = {https://openreview.net/forum?id=cGDAkQo1C0p}
}

@article{kingma2015adam,
  title     = {Adam: A Method for Stochastic Optimization},
  author    = {Kingma, Diederik P. and Ba, Jimmy},
  booktitle = {Proceedings of the 3rd International Conference on Learning Representations (ICLR)},
  year      = {2015},
  url       = {https://arxiv.org/abs/1412.6980}
}

@misc{li2024unseen,
  title         = {The Unseen {AI} Disruptions for Power Grids: {LLM}-Induced Transients},
  author        = {Li, Yuzhuo and Mughees, Mariam and Chen, Yize and Li, Yunwei Ryan},
  year          = {2024},
  url           = {https://arxiv.org/abs/2409.11416}
}

@misc{meteostat,
  title        = {Meteostat: Historical Weather and Climate Data},
  url=          {https://meteostat.net},
  note         = {Daily observations, station London Weather Centre (WMO 03779).
                  Licensed under CC BY-NC 4.0. Accessed: 2026-11-19},
}

@article{mirzavand2023explainable,
  title={{Explainable sequence-to-sequence GRU neural network for pollution forecasting}},
  author={Mirzavand Borujeni, Sara and Arras, Leila and Srinivasan, Vignesh and Samek, Wojciech},
  journal={Scientific Reports},
  volume={13},
  number={1},
  pages={9940},
  year={2023},
  publisher={Nature Publishing Group UK London}
}

@techreport{nerc2025incident,
  author      = {{North American Electric Reliability Corporation}},
  title       = {Incident Review: Considering Simultaneous Voltage-Sensitive Load Reductions},
  institution = {NERC},
  year        = {2025},
  month       = jan,
  url         = {https://www.nerc.com/globalassets/our-work/reports/event-reports/incident_review_large_load_loss.pdf},
  note        = {Accessed: 2026-11-25}
}

@misc{neso2024dno,
  author       = {{National Energy System Operator}},
  title        = {{GIS} Boundaries for {GB} {DNO} Licence Areas},
  year         = {2024},
  note         = {Edition 20240503, GeoJSON. Accessed: 2026-12-01},
  url         = {https://www.neso.energy/data-portal/gis-boundaries-gb-dno-license-areas}
}

@misc{norris2025puzzle,
  author       = {Norris, Tyler},
  title        = {The Puzzle of Low Data Center Utilization Rates},
  howpublished = {Power \& Policy (Substack)},
  year         = {2025},
  month        = aug,
  day          = {7},
  url          = {https://www.powerpolicy.net/p/the-puzzle-of-low-data-center-utilization},
  note         = {Accessed: 2026-11-23}
}

@techreport{norris2025rethinking,
  title       = {Rethinking Load Growth: Assessing the Potential for Integration of Large Flexible Loads in {US} Power Systems},
  author      = {Norris, Tyler H. and Profeta, Tim and Patino-Echeverri, Dalia and Cowie-Haskell, Adam},
  year        = {2025},
  institution = {Nicholas Institute for Energy, Environment \& Sustainability, Duke University},
  address     = {Durham, NC},
  number      = {NI R 25-01},
  url         = {https://dukespace.lib.duke.edu/items/bb350296-d7a1-4d8f-acb0-2fba9b1f03de}
}

@misc{ofgem2026curate,
  author       = {{Ofgem}},
  title        = {Curate -- Demand Connections Reform: Consultation},
  year         = {2026},
  month        = jul,
  day          = {29},
  url          = {https://www.ofgem.gov.uk/sites/default/files/2026-07/Proposed-data-centre-connection-reforms-curate-consultation-document.pdf},
  note         = {Accessed: 2026-11-09}
}

@misc{ofgem2026connect,
  author       = {{Ofgem}},
  title        = {Connect Update: Demand Connections Reform},
  year         = {2026},
  month        = jun,
  day          = {16},
  url          = {https://www.ofgem.gov.uk/sites/default/files/2026-06/demand-connections-reform-update-June.pdf},
  note         = {Accessed: 2026-11-09}
}

@misc{openmeteo,
  title        = {{Open-Meteo.com Weather API}},
  year         = {2023},
  publisher    = {Zenodo},
  url          = {https://open-meteo.com},
  note         = {Historical Forecast API, daily aggregates at 51.51\,°N, 0.13\,°W. Accessed: 2026-11-19},
}

@misc{ornaq,
  author       = {{Ornaq}},
  title        = {European Data Centre Tracker},
  url          = {https://map.ornaq.ai/},
  note         = {Accessed: 2026-11-30},
  year         = {2026}
}

@misc{schulze2025transparency,
  author       = {Schulze, Max},
  title        = {Four Key Conclusions about Data Center Environmental Transparency in the {Netherlands}},
  year         = {2025},
  month        = nov,
  howpublished = {Leitmotiv},
  url          = {https://leitmotiv.digital/publications/four-key-conclusions-data-center-environmental-transparency-neth},
  note         = {Accessed: 2026-11-26}
}

@techreport{shehabi2024datacenter,
  author      = {Shehabi, Arman and Smith, Sarah J. and Hubbard, Alex and Newkirk, Alexander and Lei, Nuoa and Siddik, Md AbuBakar and Holecek, Billie and Koomey, Jonathan G. and Masanet, Eric R. and Sartor, Dale A.},
  title       = {{2024 United States Data Center Energy Usage Report}},
  institution = {Lawrence Berkeley National Laboratory},
  number      = {LBNL-2001637},
  address     = {Berkeley, CA},
  year        = {2024},
  month       = dec,
  doi         = {10.71468/P1WC7Q},
  url         = {https://eta.lbl.gov/publications/2024-lbnl-data-center-energy-usage-report}
}

@misc{ukpn_datacentre_profiles,
  author       = {{UK Power Networks}},
  title        = {Data Centre Demand Profiles},
  year         = {2025},
  howpublished = {UK Power Networks Open Data Portal},
  url          = {https://ukpowernetworks.opendatasoft.com/explore/assets/ukpn-data-centre-demand-profiles/},
  note         = {Accessed: 2026-09-01}
}

@misc{ukpn2026dclocalauthority,
  author       = {{UK Power Networks}},
  title        = {Data Centres by Local Authority},
  howpublished = {UK Power Networks Open Data Portal},
  year         = {2026},
  note         = {Accessed: 2026-11-05},
  url          = {https://ukpowernetworks.opendatasoft.com/explore/assets/ukpn-data-centres-by-local-authority/}
}

@misc{ukpn_glossary,
  author       = {{UK Power Networks}},
  title        = {{UKPN Open Data Portal}: Glossary of Terms},
  url = {https://ukpowernetworks.opendatasoft.com/pages/glossary/},
  year         = {2026},
  note         = {Accessed: 2026-11-24}
}

\bigskip


\newpage
\begin{appendices}
\section{Load and headroom by voltage level} 
\begin{figure}[htbp]
    \centering
    \includegraphics[width=\linewidth]{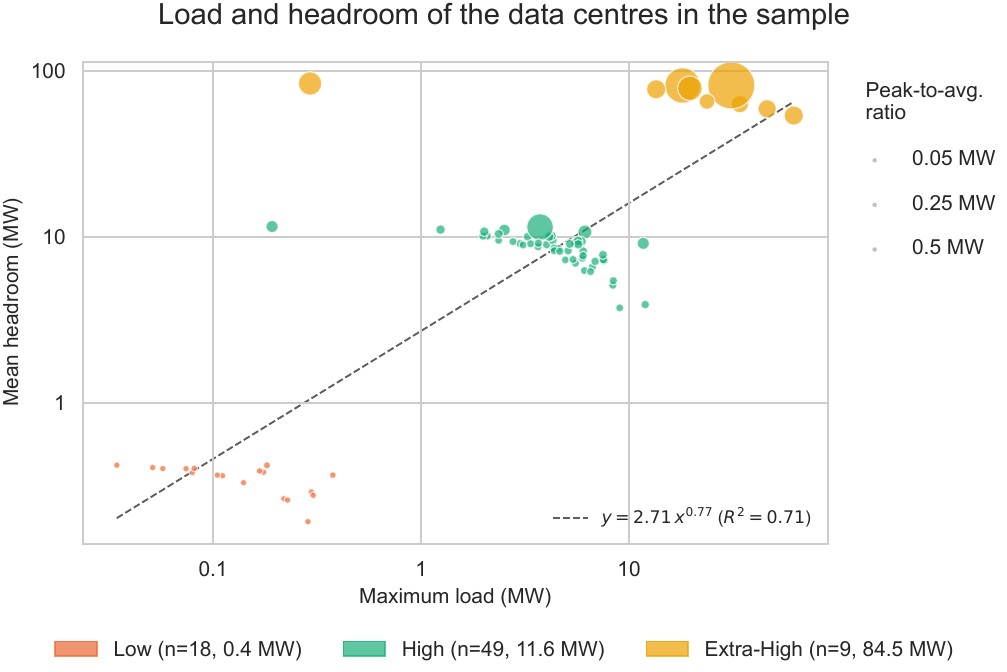}
    
\caption{Maximum load and mean headroom of the 76 data centres in the sample. Utilisation is converted to MW using the mean capacity of identified sites at the same voltage level (low 0.4 MW, high 11.6 MW, extra-high 84.5 MW). Dot size is proportional to the peak-to-average ratio. Axes are scaled logarithmically, and the least-squares fit on log scales across all units is $y = 2.71 x^{0.77}$.}

    \label{fig:headroom}
\end{figure}
\newpage
\section{Load profiles}\label{sec:daily}
Let $u^h_{i}$ and $u^d_{i}$ be respectively  the average hourly utilisation and the average daily utilisation. Then daily and weekday effect are respectively: 
\begin{align}
\bar{u}^{\text{hour}}_{i,h} &= \frac{1}{|T_h|}\sum_{t \in T_h} u_{i,t}
  & \delta^{\text{day}}_i &= \max_{0 \le h \le 23} \bar{u}^{\text{hour}}_{i,h} - \min_{0 \le h \le 23} \bar{u}^{\text{hour}}_{i,h} \label{eq:day}\\
\bar{u}^{\text{day}}_{i,d} &= \frac{1}{24}\sum_{\substack{t \in T \\ \lfloor t/24 \rfloor = d}} u_{i,t}
  & \delta^{\text{wkd}}_i &= \frac{1}{|D \setminus W|}\sum_{d \in D \setminus W} \bar{u}^{\text{day}}_{i,d} - \frac{1}{|W|}\sum_{d \in W} \bar{u}^{\text{day}}_{i,d} \label{eq:wkd}
\end{align}
where $T_h = \{t \in T : t \bmod 24 = h\}$ is the set of time steps at hour $h$,
$D$ is the set of days, and $W \subseteq D$ contains the days that fall on a Saturday or Sunday. Let $M_k \subseteq D$ contain the days that fall on month $k$. To isolate the temperature effect, we fit the regression: \begin{equation}
\bar{u}^{\text{day}}_{i,d}
  = \alpha_i
  + \sum_{k=2}^{12} \beta_k \, \mathds{1}_{d \in M_k}
  + \gamma \, \mathds{1}_{d\in W}
  + \delta^{\text{hot}} \, \max\!\left(0,\, \tau_d - 20\right)
  + \varepsilon_{i,d}
\label{eq:hot}
\end{equation}
where $\alpha_i$ are unit fixed effects, $\gamma_k$ are month effects, $\tau_d$ is the daily mean temperature in \textdegree C on day $d$, and $\varepsilon_{i,d}$ is the error term. \newline \newline
Temperature effects for individual facilities are computed by fitting the regression individually on its observations only (without $\alpha_i$). Relative effects are computed by scaling utilisation rates by the average utilisation of the facility.
\begin{table}[htbp]
    \centering
\begin{tabular}{lcccc}
\toprule
Voltage level & Extra-high  & High  & Low & All  \\
\midrule
Number of UKPN sites           & 9            & 49           & 18           & 76           \\[.5em]
Mean utilisation          & 14.8\%& 26.3\%& 20.0\%& 23.4\%\\
                          & [3–25\%]& [18–37\%]& [8–32\%]& [12–34\%]\\[.5em]
Daily effect& 0.9\%& 1.6\%& 2.1\%& 1.7\%\\
                          & [0.3–1.4\%]& [0.6–1.8\%]& [0.6–1.9\%]& [0.6–1.8\%]\\[.5em]
Weekday effect& 0.3\%& 0.6\%& 1.1\%& 0.7\%\\
                          & [0.1–0.4\%]& [0.2–0.5\%]& [0.0–0.6\%]& [0.1–0.5\%]\\[.5em]
Temperature effect & 0.2\% & 0.3\% & 0.1\% & 0.3\% \\
& [0.0–0.5\%] &  [0.0–0.5\%] & [0.1–0.4\%] & [0.0–0.5\%] \\
\bottomrule
\end{tabular}
    \caption{Voltage-level load profiles, averages with interquartile ranges. Daily: difference between average peak and trough daily demand. Weekday: difference between average consumption on weekdays and weekends. Temperature: impact of each degree above 20 \textdegree C (Section~\ref{sec:hot}). Values are shares of contracted capacity.}
    \label{tab:daily}
\end{table}
\newpage
\section{Weighted errors by voltage level} \label{sec:errors_by_voltage}
\begin{table}[htbp]
  \centering
  \begin{tabular}{l cc cc cc cc}
    \toprule
    & \multicolumn{2}{c}{Weighted RMSE $\downarrow$} & \multicolumn{2}{c}{Weighted WAPE $\downarrow$} & \multicolumn{2}{c}{Weighted Brier score $\downarrow$} & \multicolumn{2}{c}{Weighted precision $\uparrow$}\\
    \cmidrule(lr){2-3} \cmidrule(lr){4-5} \cmidrule(lr){6-7} \cmidrule(lr){8-9}
    Model & Train & Test & Train & Test & Train & Test & Train & Test\\
    \midrule
    Persistence & 0.0135          & 0.0202          & 0.0235          & 0.0317          & 0.008          & 0.012          & 0.644          & 0.727          \\
    Regression  & 0.0129          & 0.0217          & 0.0285          & 0.0465          & 0.007          & 0.011          & 0.673          & 0.787          \\
    Chronos-2   & 0.0101          & 0.0181          & 0.0168          & \textbf{0.0254} & \textbf{0.006} & \textbf{0.009} & \textbf{0.763} & \textbf{0.800} \\
    Encdec-DC   & \textbf{0.0089} & \textbf{0.0180} & \textbf{0.0151} & 0.0272          & \textbf{0.006} & \textbf{0.009} & 0.738          & 0.733          \\
    \bottomrule
  \end{tabular}

    \caption{Forecast errors pooled over units (train: 2023–24, test: 2025). Unit errors are weighted by the average site capacity at their voltage level (low 0.4 MW, high 11.6 MW, extra-high 84.5 MW). Best value per column in bold.}
    \label{tab:errors_by_level}
\end{table}
\newpage
\section{Peak forecasts}
\begin{figure}[htbp]
    \centering
    \includegraphics[width=\linewidth]{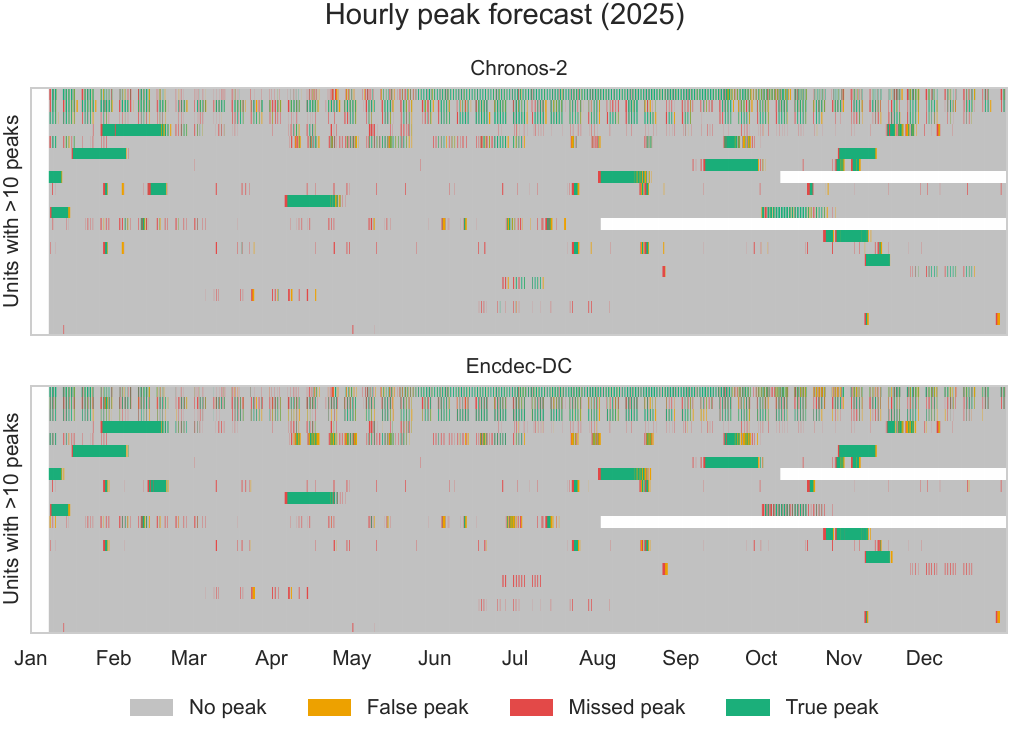}
    \caption{Hourly peak forecasts of Chronos-2 and Encdec-DC in 2025 for units with more than 10 peak hours, sorted by number of peaks. White cells are hours without a forecast.}
    \label{fig:peak_forecast}
\end{figure}
\newpage
\section{Model architecture}\label{sec:optuna}
\begin{figure*}[htbp]
  \centering
  \resizebox{\textwidth}{!}{
%

\definecolor{encblue}{HTML}{2a78d6}
\definecolor{decorange}{HTML}{eb6834}
\definecolor{embgreen}{HTML}{1baf7a}
\begin{tikzpicture}[
    font=\footnotesize,
    node distance=10mm and 6mm,
    block/.style={draw, rounded corners=2pt, align=center, minimum height=13mm,
                  minimum width=18mm, inner sep=3pt, fill=#1},
    block/.default=white,
    arrow/.style={-{Stealth[length=2mm]}, thick},
    note/.style={font=\scriptsize, align=center, text=black!75},
]
    \node[block] (in) {\textbf{Context covariates}\\$168$ $\times$ $9$};
    \node[block=black!8, right=of in] (scale) {\textbf{Window scaling}\\[2pt]$\tilde{y} = \dfrac{y-\mu}{\sigma}$};
    \node[block=encblue!15, right=of scale] (enc) {\textbf{Encoder GRU}\\$2$ layers $\times$ $1024$};
    \node[draw, circle, inner sep=1.5pt, right=8mm of enc] (cat) {$\Vert$};
    \node[block=decorange!15, right=8mm of cat] (dec) {\textbf{Decoder GRU}\\$2$ layers $\times$ $1056$};
    \node[block=decorange!15, right=of dec] (lin) {\textbf{Linear}\\$1056 \to 1$};
    \node[block=black!8, right=of lin] (un) {\textbf{Unscaling}\\[2pt]$\mu + \sigma \hat{y}$};

    \draw[arrow] (in) -- (scale);
    \draw[arrow] (scale) -- (enc);
    \draw[arrow] (enc) -- node[above, note] {}   (cat);
    \draw[arrow] (cat) -- node[above, note] {} (dec);
    \draw[arrow] (dec) -- (lin);
    \draw[arrow] (lin) -- (un);
    \draw[arrow] (un.east) -- ++(7mm, 0) node[right, align=left] {\textbf{Forecast}\\24 hours};

    \node[block=embgreen!15, below=of enc] (emb) {\textbf{DC embedding}\\Linear $76 \to 32$};
    \node[block, left=of emb] (onehot) {\textbf{DC dummy}\\$76$)};
    \draw[arrow] (onehot) -- (emb);
    \draw[arrow] (emb.east) -| node[pos=0.25, below, note] {}  (cat.south);

    \node[block, below=of dec] (fut) {\textbf{Future covariates} \\$24 \times 8$};
    \draw[arrow] (fut) -- (dec);
    \draw[arrow, dashed, black!60] (scale.north) -- ++(0, 14mm) -| node[pos=0.25, above, note] {$\mu, \sigma$} (un.north);
\end{tikzpicture}}
  \caption{Architecture of Encdec-DC. The context window is standardised by its own mean and standard deviation before being processed by a GRU. The final state of the encoder, concatenated with a site-specific embedding, initialises an autoregressive GRU decoder, whose output is rescaled with the context parameters.}
  \label{fig:encdec}
\end{figure*}
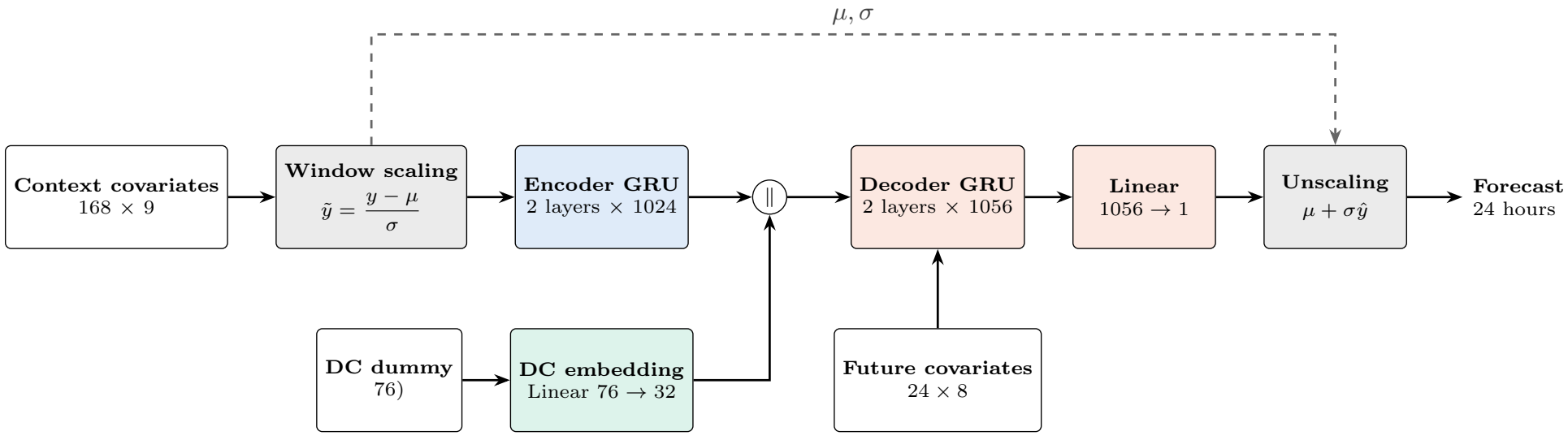

The hidden size of the GRU layers $h$ and the dimension of the embeddings $d$ are selected by grid search using Optuna~\cite{akiba2019optuna}, respectively over $h \in \{256,512,1024\}$ and $d \in \{4,8,16,32\}$. The best model, with $h:=1024$ and $d:=32$, minimises the average validation loss over the last five evaluations. Figure~\ref{fig:encdec} presents the architecture of the final model.
\section{Training parameters}\label{sec:training}
\begin{table}[htbp]
  \centering
  \begin{tabular}{l l l}
    \toprule
    Parameter & Value & Description \\
    \midrule
    Optimiser                & Adam               & Adaptive gradient-based optimiser~\cite{kingma2015adam} \\
    Validation split         & 0.2             & Fraction of training data reserved for validation \\
    Initial learning rate    & 0.001          & Step size at the start of training \\
    Decay step               & 500       & Batch iterations between learning rate decays \\
    Decay factor             & 0.5       & Multiplicative factor applied at each decay \\
    Min learning rate        & 0.00001          & Floor below which the learning rate is not decayed \\
    Batch size               & 64               & Training windows per batch, reshuffled every epoch \\
    Max epochs            & 5                & Upper limit on passes over the training data \\
    Validation freq.   & 50             & Validation on a random batch every 50 training batches\\
    Patience                  & 5               & Early stopping after 5 consecutive increases in validation loss \\
    \bottomrule
  \end{tabular}
  \caption{Training hyperparameters.}
    \label{tab:training}
\end{table}
\end{appendices}






\end{document}